\documentclass[aps,prd,amsmath,twocolumn,amssymbaps,showpacs]{revtex4-1}
\usepackage{graphicx}  
\usepackage{dcolumn}   
\usepackage{bm}        
\usepackage{amssymb}   
\usepackage{amsmath}   
\usepackage{bbm}
\usepackage{draftcopy}
\usepackage{relsize} 
\usepackage{xfrac}    
\usepackage{slashed}
\usepackage{color}
\usepackage{footnote}
\definecolor{dgreen}{cmyk}{1.,0.,1.,0.2}        
\definecolor{orange}{cmyk}{0.,0.353,1.,0.}    

\usepackage[bookmarks]{hyperref}

\newcommand{\di}{{\rm d}}

\newcommand{\tr}{{\rm tr}}

\newcommand{\be}{\begin{equation}}
\newcommand{\ee}{\end{equation}}                                                                               
\newcommand{\bea}{\begin{eqnarray}}
\newcommand{\eea}{\end{eqnarray}}

\begin{document}
\title{Nontrivial QCD Phases in the Early Universe with a Primordial Magnetic Field}

\author{Gaoqing Cao}
\affiliation{School of Physics and Astronomy, Sun Yat-sen University, Zhuhai 519088, China}

\date{\today}

\begin{abstract}
In this work, we explore the nontrivial QCD phases, namely pion superfluidity and rho superconductivity, in the early Universe in the presence of lepton-flavor asymmetry and a primordial magnetic field. Within the three-flavor Polyakov--Nambu--Jona-Lasinio model for the strong-interaction sector, we map out the regimes of these nontrivial superconducting phases using the Ginzburg--Landau approximation, based on the previous finding that these superconducting phases are of type-II. When only trivial chiral phases are considered, a first-order transition appears at large lepton-flavor asymmetries and magnetic fields. However, once the nontrivial superconducting phases are included, their regimes fully cover the critical regions of the chiral phase transition, making the first-order transition ambiguous. For the nontrivial phases themselves, several important findings emerge: 1. The regime of pion superfluidity is much larger when its nature is assumed to be type-II rather than type-I, which consistently confirms our starting point. 2. The regime of rho superconductivity extends well beyond that of pion superfluidity at large magnetic fields, indicating that rho superconductivity could be the true ground state in the early Universe. 3. Rho superconductivity can completely overwhelm pion superfluidity when the lepton-flavor asymmetry or the magnetic field is sufficiently large. In future work, it is crucial to clarify the nature of the overlapping regime between pion superfluidity and rho superconductivity at large magnetic fields, since a first-order transition inside this region could generate the characteristic gravitational waves of the QCD epoch.
\end{abstract}


\maketitle

\section{Introduction}
There are three main kinds of many-body systems in which the strong interaction, or quantum chromodynamics (QCD), plays an important role: the early Universe, compact stars, and heavy-ion collisions~\cite{CAO:2024eig}. Among them, compact stars and heavy-ion collisions have been extensively explored, whereas the QCD epoch of the early Universe has received less attention. In fact, the early Universe is full of phase transitions~\cite{Baumann:2022mni}, with the electroweak (EW) and QCD transitions among the earliest. The first-order EW transition is usually of great interest, since baryogenesis~\cite{Trodden:1998ym} and strong primordial magnetic fields~\cite{Vachaspati:1991nm,Son:1998my,Grasso:2000wj} could be generated there, and the associated gravitational waves could leave relics in the present-day Universe~\cite{Kosowsky:1992rz,Child:2012qg,Lewicki:2020azd,Wei:2022poh}. Since the baryon density is very small in the early Universe~\cite{Planck:2015fie}, the corresponding QCD transition is usually expected to be a trivial crossover, as indicated by lattice QCD simulations~\cite{Aoki:2006we,Bhattacharya:2014ara}, similar to that in heavy-ion collisions~\cite{Floris:2014pta,Adamczyk:2017iwn}. However, the QCD epoch becomes quite nontrivial when a large lepton-flavor asymmetry is introduced, since the charged pion superfluid phase could be more favored in the presence of the accompanying large isospin chemical potential~\cite{Son:2000xc, Vovchenko:2020crk,Middeldorf-Wygas:2020glx,Cao:2021gfk}. The situation becomes more interesting if the primordial magnetic field is taken into account: motivated by the Meissner effect induced by a magnetic field~\cite{Fetter2003b}, the charged pion superfluid was assumed to be a type-I superconductor, and the characteristic frequency of the gravitational waves produced during the first-order QCD transition was explored~\cite{Cao:2022fow}.

However, studies within chiral perturbation theory~\cite{Adhikari:2015wva,Adhikari:2018fwm} indicated that the charged pion superfluid is actually a type-II superconductor, thanks to the strong interaction. Inspired by this, the competition between pion superfluidity and rho superconductivity has recently been explored in isospin matter by applying the Ginzburg--Landau approximation within both two- and three-flavor Nambu--Jona-Lasinio models~\cite{Ke:2026run,Cao:2026cfl}. Rho superconductivity was found to be more favored at large magnetic fields, since the lowest energy of the charged pion would exceed that of the charged rho with increasing magnetic field, consistent with lattice QCD results~\cite{Bali:2017ian,Ding:2020hxw,Ding:2026qzu}. In fact, these circumstances are closely related to the environment in the early Universe, where a strong primordial magnetic field could be present and lepton-flavor asymmetry could introduce an ``isospin'' effect into the QCD matter~\cite{Vovchenko:2020crk,Middeldorf-Wygas:2020glx,Cao:2021gfk}. Nevertheless, the situation in the early Universe is more complicated: besides the isospin chemical potential and magnetic field, temperature and baryon chemical potential also enter the strong-interaction sector. It is urgent to answer whether the proposed rho superconductivity can indeed exist in the early Universe, since this might help in searching for a first-order QCD transition through its gravitational-wave relics~\cite{Cao:2022fow,Witten:1984rs}. Related to the latter point, it is worth mentioning that charged kaon superfluidity has been explored in the early Universe but was found to be disfavored by pion superfluidity~\cite{Cao:2024fyk}.

The paper is organized as follows. In Sec.~\ref{phase}, we explore the trivial chiral phases and nontrivial superconducting phases of the early-Universe QCD epoch within the extended three-flavor Polyakov--Nambu--Jona-Lasinio (PNJL) model, taking into account both lepton-flavor asymmetry and the primordial magnetic field. The formalism for the chiral phases at the mean-field level is developed in Sec.~\ref{CP}, and that for the nontrivial superconducting phases within the Ginzburg--Landau approximation is developed in Sec.~\ref{superconducting}. Sec.~\ref{CP} is divided into two parts: the strong-interaction sector, which is the most relevant and involved, in Sec.~\ref{PNJLB}, and the coexisting electroweak-interaction sector in Sec.~\ref{EWB}, while the expressions and regularizations of the Ginzburg--Landau coefficients are given in Sec.~\ref{GLsL}. Numerical results and accompanying discussions are presented in Sec.~\ref{numerical}. Finally, we summarize our main results and outline future perspectives in Sec.~\ref{summary}.

\section{Formalism within the Three-Flavor PNJL Model}\label{phase}
In this section, the well-known three-flavor PNJL model~\cite{Klevansky:1992qe,Hatsuda:1994pi,Fukushima:2017csk} is extended to study the strongly interacting QCD sector in the early Universe. We then explore the possibilities of nontrivial QCD phases, such as pion superfluidity and rho superconductivity, in the presence of lepton-flavor asymmetries and a primordial magnetic field.

\subsection{Chiral Phases in a Magnetic Field}\label{CP}
Following the previous conventions~\cite{Cao:2022fow}, we refer to phases with only scalar field condensations as chiral phases, in which a homogeneous magnetic field may be present simultaneously. These chiral phases connect continuously to the nontrivial superconducting phases across their boundaries if the latter are of type-II, that is, if the corresponding phase transitions are of second order. Thus, they provide a basis for searching for type-II superconducting phases~\cite{Ke:2026run,Cao:2026cfl}, and we first lay out the full formalism for the chiral phases in this section.

\subsubsection{The Strong-Interaction Sector}\label{PNJLB}
To explore rho-meson superconductivity in a primordial magnetic field, we modify the PNJL Lagrangian of Ref.~\cite{Cao:2022fow} by including vector interaction channels:
\begin{eqnarray}
{\cal L}_{\rm PNJL}\!&=&-{B^2\over 2}\!+\!\bar\psi\!\left[i\slashed{D}\!-\!i\gamma^4\!\!\left(\!ig{\cal A}^4\!+\!Q_{\rm q}\mu_{\rm Q}\!+\!{\mu_{\rm B}\over3}\!\right)\!-\!m_0\right]\!\psi\nonumber\\
&&\!\!+G_S\!\left[(\bar\psi\lambda^a\psi)^2\!+\!(\bar\psi i\gamma_5\lambda^a\psi)^2\right]-G_V\left[\left(\bar\psi\gamma^\mu\lambda^a\psi\right)^2\right.\nonumber\\
&&\left.\!\!+\left(\bar\psi i\gamma^\mu\gamma_5\lambda^a\psi\right)^2\right]\!+\!{\cal L}_{\rm tH}\!-\!V(L)\label{LH}
\end{eqnarray}
where the flavor index $a=0\text{--}8$ and the Lorentz index $\mu=1\text{--}4$ are summed over whenever they appear twice in a given term. Here, $D_\mu=\partial_\mu+i\,Q_{\rm q}eA_\mu$ is the covariant derivative, and the field variables are defined as follows: $B$ is the magnetic field with $A_\mu$ the corresponding vector potential, $\psi=(u,d,s)^T$ is the three-flavor quark field, and the Polyakov loop is $L={1\over N_{\rm c}}\tr\,e^{ig\int\di x_4{\cal A}^4}$ with ${\cal A}^4=A^{\rm 4c}T^{\rm c}/2$ the non-Abelian gauge field. For quarks, the current-mass and electric-charge-number matrices are, respectively,
 \bea
 m_0&\equiv&{\rm diag}(m_{\rm 0u},m_{\rm 0d},m_{\rm 0s}),\nonumber\\
 Q_{\rm q}&\equiv&{\rm diag}(q_{\rm u},q_{\rm d},q_{\rm s})={1\over3}{\rm diag}(2,-1,-1);
 \eea
and the interaction matrices $\lambda^0=\sqrt{2/3}~\mathbbm{1}_3$ and $\lambda^i~(i=1,\dots,8)$ are Gell-Mann matrices in flavor space.

For later use, the 't Hooft term, ${\cal L}_{\rm tH}\equiv-K\sum_{t=\pm}{\rm Det}~\bar\psi\Gamma^t\psi$, can be rewritten as~\cite{Klevansky:1992qe,Hatsuda:1994pi}
\bea
\!\!\!\!\!\!\!\!{\cal L}_{\rm tH}\!=\!-{K\over2}\sum_{t=\pm}\epsilon_{ijk}\epsilon_{imn}(\bar{\psi}^i\Gamma^t{\psi}^i)(\bar{\psi}^j\Gamma^t{\psi}^m)(\bar{\psi}^k\Gamma^t{\psi}^n)
\eea
with $\epsilon_{ijk}$ the Levi-Civita symbol and the interaction vertices $\Gamma^\pm=\mathbbm{1}_4\pm\gamma_5$ for the right- and left-handed channels, respectively. Note that the Einstein summation convention is used for the flavor indices $i,j,k,m,n$, with $1,2,3$ corresponding to $u,d,s$. Finally, the pure-gluon potential $V(L)$ is usually obtained by fitting to lattice QCD data. Assuming $L$ to be real, we adopt the following form:
 \bea
{V(L)\over T^4}&=&-{1\over2}\left(3.51-{2.47\over\tilde{T}}+{15.2\over\tilde{T}^{2}}\right)L^2-{1.75\over\tilde{T}^{3}}\nonumber\\
&&\times\ln\left[1-6\,L^2+8\,L^3-3L^4\right],
\eea
where $\tilde{T}\equiv T/T_0$ is the reduced temperature and $T_0=0.27\,{\rm GeV}$~\cite{Fukushima:2017csk}.

In the chiral phases, we consider only nonzero chiral condensations, $\sigma_{\rm i}\equiv\langle\bar{\psi}^i{\psi}^i\rangle$. Then the 't Hooft term ${\cal L}_{\rm tH}$ can be reduced to effective four-fermion interactions in the Hartree approximation~\cite{Klevansky:1992qe},
\begin{widetext}
\bea
{\cal L}_{\rm tH}^4
&=&-{K\over6}\Big\{2\sum_{\rm f=u,d,s}\sigma_{f}(\bar{\psi}\lambda^0\psi)^2-3\sigma_s\sum_{i=1}^3(\bar{\psi}\lambda^i\psi)^2
-3\sigma_{\rm d}\sum_{i=4}^5(\bar{\psi}\lambda^i\psi)^2-3\sigma_{\rm u}\sum_{i=6}^7(\bar{\psi}\lambda^i\psi)^2+(\sigma_s\!-\!2\sigma_{\rm u}\!-\!2\sigma_{\rm d})(\bar{\psi}\lambda^8\psi)^2\nonumber\\
&&+\sqrt{2}(2\sigma_s\!-\!\sigma_{\rm u}\!-\!\sigma_{\rm d})(\bar{\psi}\lambda^0\psi)(\bar{\psi}\lambda^8\psi)-\sqrt{6}(\sigma_{\rm u}\!-\!\sigma_{\rm d})(\bar{\psi}\lambda^3\psi)(\bar{\psi}\lambda^0\psi-\sqrt{2}\bar{\psi}\lambda^8\psi)\Big\}-(\lambda^a\rightarrow i\lambda^a\gamma^5).
\eea
Then the three-flavor Lagrangian density reduces to a form containing only four-fermion effective interactions:
\begin{eqnarray}
\!\!\!\!\!\!{\cal L}_{\rm PNJL}^4&\!\!=\!&-{B^2\over 2}\!-\!V(L)\!+\!\bar\psi\!\left[i\slashed{D}\!-\!i\gamma^4\left(\!ig{\cal A}^4\!+\!Q_{\rm q}\mu_{\rm Q}\!+\!{\mu_{\rm B}\over3}\!\right)\!-\!m_0\right]\!\psi\!+\!\left[G_{ab}^-(\bar\psi\lambda^a\psi)(\bar\psi\lambda^b\psi)\!+\!G_{ab}^+(\bar\psi i\gamma_5\lambda^a\psi)(\bar\psi i\gamma_5\lambda^b\psi)\right]\!\nonumber\\
&&-G_V\left[\left(\bar\psi\gamma^\mu\lambda^a\psi\right)^2\!+\!\left(\bar\psi i\gamma^\mu\gamma_5\lambda^a\psi\right)^2\right],\label{NJL4}
\end{eqnarray}
where the nonvanishing elements of the symmetric coupling matrices $G^\pm$ are given by~\cite{Klevansky:1992qe}
\begin{eqnarray}
&&G_{00}^\mp=G\mp {K\over3}\sum_{\rm f=u,d,s}\sigma_{f},~G_{11}^\mp=G_{22}^\mp=G_{33}^\mp=G\pm {K\over2}\sigma_s,~G_{44}^\mp=G_{55}^\mp=G\pm {K\over2}\sigma_{\rm d},~G_{66}^\mp=G_{77}^\mp=G\pm {K\over2}\sigma_{\rm u},\nonumber\\
&&G_{88}^\mp=G\mp {K\over6}(\sigma_s-2\sigma_{\rm u}-2\sigma_{\rm d}),~G_{08}^\mp=\mp {\sqrt{2}K\over12}(2\sigma_s\!-\!\sigma_{\rm u}\!-\!\sigma_{\rm d}),~G_{38}^\mp=-\sqrt{2}G_{03}^\mp=\mp {\sqrt{3}K\over6}(\sigma_{\rm u}\!-\!\sigma_{\rm d}).
\end{eqnarray}
The effective Lagrangian is similar to that of the two-flavor NJL model~\cite{Klevansky:1992qe,Hatsuda:1994pi}; thus the ground state and collective excitations can be explored in a similar way.

Contracting one more pair of field and conjugate-field operators in ${\cal L}_{\rm tH}^4$, we find~\cite{Klevansky:1992qe}
\begin{eqnarray}
{\cal L}_{\rm tH}^2&=&-\sum_{s=\pm}^{i(\neq j\neq k)}K\langle\bar{\psi}^j\Gamma^s{\psi}^j\rangle\langle\bar{\psi}^k\Gamma^s{\psi}^k\rangle[\bar{\psi}^i\Gamma^s{\psi}^i]=-2K\sigma_j\sigma_k\bar{\psi}^i{\psi}^i\  (i\neq j\neq k, j<k),
\end{eqnarray}
which, together with the contributions from the original four-quark interactions, gives the effective quark masses
\begin{eqnarray}\label{massi}
m_i&=&m_{0i}-4G\sigma_i+2K\sigma_j\sigma_k.
\end{eqnarray}
To evaluate the quark masses, the corresponding gap equations can be derived directly from the definitions of the chiral condensations~\cite{Klevansky:1992qe},
\begin{eqnarray}
\sigma_i\equiv\langle\bar{\psi}^i{\psi}^i\rangle=-{i\over V_4}{\rm Tr}~{\cal S}_{i},
\end{eqnarray}
where ${\cal S}_{i}$ are the quark propagators in a constant magnetic field, with the following form in energy-momentum space~\cite{Cao:2021rwx}:
\begin{eqnarray}
\hat{{\cal S}}_{\rm i}({k})
&=&i\int {\di s}\exp\Big\{-i (m_{\rm i}^{2}+{k}_4^2+k_3^2)s-i{\tan(q_{\rm i}eBs)\over q_{\rm i}eB}(k_1^2+k_2^2)\Big\}\left[m_{\rm i}-\gamma^4k_4\!-\!\gamma^3k_3\!-\!\gamma^2(k_2+{\tan(q_{\rm i}eBs)}k_1)\right.\nonumber\\
&&\left.-\gamma^1(k_1-{\tan(q_{\rm i}eBs)}k_2)\right]\Big[1
+{\gamma^1\gamma^2\tan(q_{\rm i}eBs)}\Big].\label{prop_m}
\end{eqnarray}

After vacuum regularization, the gap equations become~\cite{Cao:2021rwx}
\begin{eqnarray}
-\sigma_{f}
&=&N_c{{m_f}^3\over2\pi^2}\Big[\tilde{m}_f^{-1}\Big({1+\tilde{m}_f^{-2}}\Big)^{1\over2}-\ln\Big({\tilde m}_f^{-1}
+\Big({1+\tilde{m}_f^{-2}}\Big)^{1\over2}\Big)\Big]+N_c{m_{f}\over4\pi^2}\int_0^\infty {ds\over s^2}e^{-m_{f}^2s}\left({q_{f}eBs
	\over\tanh(q_{f}eBs)}-1\right)\nonumber\\
&&-6\sum_{\rm u=\pm}{|q_{f}eB|\over 2\pi}\sum_{n=0}^\infty\alpha_{\rm n}\int_{-\infty}^\infty {\di  k_3\over2\pi}{m_{f}
\over E_{f}^{n}}F_{f}^{u}(E_{f}^{n},L,T,\mu_{\rm Q},\mu_{\rm B}),\label{mgap}
\end{eqnarray}
where the reduced masses are $\tilde{m}_f\equiv{m_f/\Lambda}$, the Landau-level factor is $\alpha_{\rm n}=1-\delta_{\rm n0}/2$, the particle energies are $E_{f}^{n}(k_3,m_{f})=(2n|q_{f}eB|+k_3^2+m_{f}^2)^{1/2}$, and the fermion distribution functions are
\bea
F_{f}^{u}(E_{f}^{n},L,T,\mu_{\rm Q},\mu_{\rm B})\equiv{L\,e^{-{1\over T}\left(E_{f}^{n}-u\left(q_{f}\mu_{\rm Q}+{\mu_{\rm B}\over 3}\right)\right)}+2L\,e^{-{2\over T}\left(E_{f}^{n}-u\left(q_{f}\mu_{\rm Q}+{\mu_{\rm B}\over 3}\right)\right)}+e^{-{3\over T}\left(E_{f}^{n}-u\left(q_{f}\mu_{\rm Q}+{\mu_{\rm B}\over 3}\right)\right)}\over 1+3L\,e^{-{1\over T}\left(E_{f}^{n}-u\left(q_{f}\mu_{\rm Q}+{\mu_{\rm B}\over 3}\right)\right)}+3L\,e^{-{2\over T}\left(E_{f}^{n}-u\left(q_{f}\mu_{\rm Q}+{\mu_{\rm B}\over 3}\right)\right)}+e^{-{3\over T}\left(E_{f}^{n}-u\left(q_{f}\mu_{\rm Q}+{\mu_{\rm B}\over 3}\right)\right)}}.
\eea
Accordingly, the thermodynamic potential of the quark sector can be obtained consistently by combining the definitions of the effective masses in Eq.~\eqref{massi} with the integrations over $m_{f}$ in Eq.~\eqref{mgap} as~\cite{Cao:2023bmk}
	\begin{eqnarray}
	\Omega_{\rm q}(B)&=&2G\sum_{{\rm f}=u,d,s}\sigma_{f}^2-4K\prod_{{\rm f}=u,d,s}\sigma_{f}-N_c\sum_{{\rm f}=u,d,s}\left\{{{m_f}^4\over8\pi^2}\Big[\tilde{m}_f^{-1}\Big(1+{2\tilde{m}_f^{-2}}\Big)\Big({1+{\tilde{m}_f^{-2}}}\Big)^{1\over2}-\ln\Big({\tilde{m}_f^{-1}}
+\Big({1+{\tilde{m}_f^{-2}}}\Big)^{1\over2}\Big)\Big]\right.\nonumber\\
&&-{1\over8\pi^2}\int_0^\infty {ds\over s^3}\left(e^{-m_{f}^2s}\!-\!e^{-{m_{f}^{\rm v}}^2s}\right)\left({q_{f}eBs
	\over\tanh(q_{f}eBs)}\!-\!1\right)-{1\over8\pi^2}\int_0^\infty {ds\over s^3}e^{-{m_{f}^{\rm v}}^2s}\left({q_{f}eBs
	\over\tanh(q_{f}eBs)}\!-\!1\!-\!{1\over 3}(q_{f}eBs)^2\right)\nonumber\\
&&\left.+2T\sum_{\rm u=\pm}{|q_{f}eB|\over 2\pi}\sum_{n=0}^\infty\alpha_{\rm n}\int_{-\infty}^\infty {\di  k_3\over2\pi}K_{f}^{u}(E_{f}^{n},L,T,\mu_{\rm Q},\mu_{\rm B})\right\}\label{Omgq}
\end{eqnarray}
with $m_{f}^{\rm v}$ the dynamical masses in the vacuum and the auxiliary function
$$K_{f}^{u}(E_{f}^{n},L,T,\mu_{\rm Q},\mu_{\rm B})={1\over N_{\rm c}}\ln\left[1+3L\,e^{-{1\over T}\left(E_{f}^{n}-u\left(q_{f}\mu_{\rm Q}+{\mu_{\rm B}\over 3}\right)\right)}+3L\,e^{-{2\over T}\left(E_{f}^{n}-u\left(q_{f}\mu_{\rm Q}+{\mu_{\rm B}\over 3}\right)\right)}+e^{-{3\over T}\left(E_{f}^{n}-u\left(q_{f}\mu_{\rm Q}+{\mu_{\rm B}\over 3}\right)\right)}\right].$$
Because the magnetizations from quarks and leptons are relatively small for the magnetic fields considered in the chiral phases and in their transitions to type-II superconductors~\cite{Cao:2022fow}, we assume the external magnetic field to be equal to $B$ and take the physically relevant Gibbs free energy to be $\Omega_{\rm G}=-{B^2\over 2}+V(L)+\Omega_{\rm q}(B)$ for further calculations.

With the state function $\Omega_{\rm G}$, all thermal quantities can be calculated. In addition to the mass gap equations in Eq.~\eqref{mgap}, the gap equation for the Polyakov loop $L$ follows from the extremal condition $\partial_{\rm L}\Omega_{\rm G}=0$ as~\cite{Cao:2022fow}
\bea
&&T^3\!\!\left[-\left(3.51\!-{2.47\over\tilde{T}}\!+\!{15.2\over\tilde{T}^{2}}\right)L\!+\!{1.75\over\tilde{T}^{3}}{12L(1-L)^2\over1\!-\!6L^2\!+\!8L^3\!-\!3L^4}\right]={6}\sum_{\rm f=u,d,s}\sum_{\rm u=\pm}{|q_{f}eB|\over 2\pi}\sum_{n=0}^\infty\alpha_{\rm n}\int_{-\infty}^\infty {\di  k_3\over2\pi}\nonumber\\
&&{\,e^{-{1\over T}\left(E_{f}^{n}-u\left(q_{f}\mu_{\rm Q}+{\mu_{\rm B}\over 3}\right)\right)}+\,e^{-{2\over T}\left(E_{f}^{n}-u\left(q_{f}\mu_{\rm Q}+{\mu_{\rm B}\over 3}\right)\right)}\over 1+3L\,e^{-{1\over T}\left(E_{f}^{n}-u\left(q_{f}\mu_{\rm Q}+{\mu_{\rm B}\over 3}\right)\right)}+3L\,e^{-{2\over T}\left(E_{f}^{n}-u\left(q_{f}\mu_{\rm Q}+{\mu_{\rm B}\over 3}\right)\right)}+e^{-{3\over T}\left(E_{f}^{n}-u\left(q_{f}\mu_{\rm Q}+{\mu_{\rm B}\over 3}\right)\right)}}.
\eea
The expressions for the entropy, electric charge number, and baryon number densities can be derived from the standard thermodynamic relations as~\cite{Cao:2022fow}
\bea
s_{\rm q,g}\!&=&\!2N_{\rm c}\!\sum_{\rm f=u,d,s}\!\sum_{\rm u=\pm}{|q_{f}eB|\over 2\pi}\!\sum_{n=0}^\infty\alpha_{\rm n}\!\int_{-\infty}^\infty\! {\di  k_3\over2\pi}\left[K_{f}^{u}(E_{f}^{n},L,T,\mu_{\rm Q},\mu_{\rm B})+{1\over T}\left(E_{f}^{n}-u\left(q_{f}\mu_{\rm Q}+{\mu_{\rm B}\over 3}\right)\right)F_{f}^{u}(E_{f}^{n},L,T,\mu_{\rm Q},\mu_{\rm B})\right]\nonumber\\
&&+T^3\left\{{1\over2}\left(4\times3.51-3\times{2.47\over\tilde{T}}+2\times{15.2\over\tilde{T}^{2}}\right)L^2+{1.75\over\tilde{T}^{3}}\ln\left[1-6L^2+8L^3-3L^4\right]\right\},\label{s_B}\\
n_{\rm Q}^{\rm q}\!&=&\!2N_{\rm c}\sum_{\rm f=u,d,s}\sum_{\rm u=\pm}{|q_{f}eB|\over 2\pi}\sum_{n=0}^\infty\alpha_{\rm n}\int_{-\infty}^\infty {\di  k_3\over2\pi}u\,q_{f}F_{f}^{u}(E_{f}^{n},L,T,\mu_{\rm Q},\mu_{\rm B}),\label{nQ_B}\\
n_{\rm B}\!&=&\!{2N_{\rm c}\over3}\sum_{\rm f=u,d,s}\sum_{\rm u=\pm}{|q_{f}eB|\over 2\pi}\sum_{n=0}^\infty\alpha_{\rm n}\int_{-\infty}^\infty {\di  k_3\over2\pi}uF_{f}^{u}(E_{f}^{n},L,T,\mu_{\rm Q},\mu_{\rm B}).\label{nB_B}
\eea

\subsubsection{The Electroweak Interaction Sector}\label{EWB}
For completeness, the quantum electroweak dynamics (QEWD) sector should be included when studying the early Universe. In the free-gas approximation, the relevant thermodynamic potentials are~\cite{Kapusta2006,Schwinger:1951nm}
\bea
\Omega_\gamma&=&2T\int{\di^3k\over(2\pi)^3}\log\left(1-e^{- k/T}\right),\\
\Omega_{\rm l}&=&\sum^{\rm i=e,\mu,\tau}\left\{-T\sum_{u=\pm}\int{\di^3k\over(2\pi)^3}\log\left[1+e^{- (k-u\,\mu_{\rm i})/T}\right]+{1\over8\pi^2}\int_0^\infty{\di s\over s^3}e^{-m_{\rm i}^2s}\left[{eBs\over\tanh(eBs)}-1-{1\over3}(eBs)^2\right]\right.\nonumber\\
&&\left.-2T\sum_{u=\pm}{|eB|\over 2\pi}\sum_{n=0}^\infty\alpha_{\rm n}\int_{-\infty}^\infty {\di  k_3\over2\pi}\log\left[1+e^{- \left(\epsilon_{\rm i}^{n}(k_3,eB)-u\,(-\mu_{\rm Q}+\mu_{\rm i})\right)/T}\right]\right\},\label{OmegaBl}
\eea
where the degeneracy is one for neutrinos and antineutrinos because of their definite chiralities, and $\epsilon_{\rm i}^{n}(k_3,eB)=(k_3^2+2n|eB|+m_{\rm i}^2)^{1/2}$. The corresponding entropy, electric charge number, and lepton-flavor number densities are~\cite{Cao:2022fow}
\bea
s_\gamma&=&2\int{\di^3k\over(2\pi)^3}\left[-\log\left(1-e^{- k/T}\right)+{k/T\over e^{k/T}-1}\right],\\
s_{\rm l}&=&\sum^{\rm i=e,\mu,\tau}_{u=\pm}\left\{\int{\di^3k\over(2\pi)^3}
\left\{\log\left[1+e^{- (k-u\,\mu_{\rm i})/T}\right]+{(k-u\,\mu_{\rm i})/T\over1+e^{(k-u\,\mu_{\rm i})/T}}\right\}+2\sum_{u=\pm}{|eB|\over 2\pi}\sum_{n=0}^\infty\alpha_{\rm n}\int_{-\infty}^\infty {\di  k_3\over2\pi}\right.\nonumber\\
&&\left.\left\{\log\left[1+e^{- \left(\epsilon_{\rm i}^{n}(k_3,eB)-u\,(-\mu_{\rm Q}+\mu_{\rm i})\right)/T}\right]+{\left(\epsilon_{\rm i}^{n}(k_3,eB)-u\,(-\mu_{\rm Q}+\mu_{\rm i})\right)/T\over1+e^{\left(\epsilon_{\rm i}^{n}(k_3,eB)-u\,(-\mu_{\rm Q}+\mu_{\rm i})\right)/T}}\right\}\right\},\\
n_{\rm Q}^{\rm l}&=&2T\sum^{\rm i=e,\mu,\tau}_{u=\pm}{|eB|\over 2\pi}\sum_{n=0}^\infty\alpha_{\rm n}\int_{-\infty}^\infty {\di  k_3\over2\pi}{-u\over1+e^{\left(\epsilon_{\rm i}^{n}(k_3,eB)-u\,(-\mu_{\rm Q}+\mu_{\rm i})\right)/T}},\\
n_{\rm i}&=&T\sum_{u=\pm}\int{\di^3k\over(2\pi)^3}{u\over1+e^{(k-u\,\mu_{\rm i})/T}}+2T\sum_{u=\pm}{|eB|\over 2\pi}\sum_{n=0}^\infty\alpha_{\rm n}\int_{-\infty}^\infty {\di  k_3\over2\pi}{u\over1+e^{\left(\epsilon_{\rm i}^{n}(k_3,eB)-u\,(-\mu_{\rm Q}+\mu_{\rm i})\right)/T}}.
\eea
\end{widetext}

Finally, including both the QCD and QEWD sectors, the total thermodynamic potential, entropy, electric charge number, and lepton number densities are respectively
\bea
\Omega&=&\Omega_\gamma+\Omega_{\rm l}+\Omega_{\rm G},\,
s=s_\gamma\!+\!s_{\rm l}\!+\!s_{\rm q,g},\nonumber\\
n_{\rm Q}&=&n_{\rm Q}^{\rm l}\!+\!n_{\rm Q}^{\rm q},\ \ \ \ \ \ \ \,
n_{\rm l}=\!\sum_{\rm i=e,\mu,\tau} \!\! n_{\rm i}\nonumber
\eea
in the QCD epoch of the early Universe. To characterize the expansion of the early Universe, we define the reduced quantities
\bea
b=n_{\rm B}/s,\ l=n_{\rm l}/s,\ l_{\rm i}=n_{\rm i}/s
\eea
following the conventions~\cite{Planck:2015fie}. Because total baryon and lepton numbers are conserved, $b$ and $l$ are usually taken as constants after the electroweak epoch of the early Universe. However, individual lepton flavors are not necessarily conserved because of neutrino-flavor mixing~\cite{Cao:2021gfk}, especially on long time scales; therefore, we take $l_{\rm i}$ to be constant during the QCD epoch but vary the value of $l_{\rm e}+l_{\rm \mu}$ in this work.

\subsection{Instability to Pion Superfluidity or Rho Superconductivity}\label{superconducting}
Based on the effective Lagrangian~\eqref{NJL4}, which contains only four-fermion interactions, the mesonic properties can be studied in the standard random-phase approximation (RPA)~\cite{Klevansky:1992qe}. Introducing auxiliary fields via the Hubbard--Stratonovich transformation,
\begin{equation}
\begin{aligned}
S^a &\equiv-2G_{\rm aa}^-\,\bar{\psi}\lambda^a\psi, &
P^a &\equiv-2G_{\rm aa}^+\,\bar{\psi}i\gamma_5\lambda^a\psi,\\
V^{a\mu} &\equiv-2G_{\rm V}\,\bar{\psi}\gamma^{\mu}\lambda^a\psi, &
A^{a\mu} &\equiv-2G_{\rm V}\,\bar{\psi}i\gamma^{\mu}\gamma_5\lambda^a\psi,
\end{aligned}
\end{equation}
the Lagrangian~\eqref{NJL4} can be transformed into
\bea
\mathcal{L}\!&=&\! \bar{\psi}\Bigl[ i\slashed{D}\!-\!i\gamma^4\!\left(\!ig{\cal A}^4\!+\!Q_{\rm q}\mu_{\rm Q}\!+\!{\mu_{\rm B}\over3}\!\right)\!\!-\!m_0\!-\!\lambda^a(S^a \!\!+\!i\gamma_5P^a \!\!-\!\nonumber\\
&&\!\slashed{V}^{a}\!\!\!-\!\!\slashed{A}^{a}i\gamma_5)\Bigr]\psi\!-\!\frac{(S^a)^2}{4G_{aa}^-}\!-\!\frac{(P^a)^2}{4G_{aa}^+}\!+\!\frac{V^{a\mu}V_{\mu}^{ a}\!\!+\!\!A^{a\mu}A_{\mu}^{ a}}{4G_{\rm V}}\!+\!\cdots\nonumber\\
\eea
with $\slashed{X}\equiv X^\mu\gamma_\mu$ and the ellipsis denoting the mixing terms in the channels $a=0,3,8$. In the presence of a magnetic field, it is more convenient to redefine the pseudoscalar and vector fields in electric-charge eigenstates as~\cite{Cao:2026cfl}
\begin{widetext}
\bea
&&\!\!\!\!\eta^0=P^0, \pi^0 =P^3, \eta^8=P^8, \pi^{\pm} \!=\!\frac{1}{\sqrt{2}}(P^1\!\mp\! iP^2), K^\pm\!=\!\frac{1}{\sqrt{2}}(P^4\!\mp\! iP^5), K^0\!=\!\frac{1}{\sqrt{2}}(P^6\!+\!iP^7), \bar{K}^0\!=\!\frac{1}{\sqrt{2}}(P^6\!-\!iP^7)\nonumber\\
&&\!\!\!\!\omega =V^{ 0}, \rho^{0} =V^{3}, \phi_8=V^{ 8},
\rho^{\pm}\!=\!\frac{1}{\sqrt{2}}(V^{1}\!\mp\! iV^{2}), K^{*\pm}\!=\!\frac{1}{\sqrt{2}}(V^{4}\!\mp\! iV^{5}), K^{*0}\!=\!\frac{1}{\sqrt{2}}(V^{6}\!+\!iV^{7}), \bar{K}^{*0}\!=\!\frac{1}{\sqrt{2}}(V^{6}\!-\!iV^{7}).
\eea
Then the Lagrangian becomes
\bea
\mathcal{L}&=&\bar{\psi}\Bigl[ i\slashed{D}\!-\!i\gamma^4\left(\!ig{\cal A}^4\!+\!Q_{\rm q}\mu_{\rm Q}\!+\!{\mu_{\rm B}\over3}\!\right)\!-\!m_0\!-\!S^a\lambda^a \!-\!i\gamma_5(\eta^0\lambda^0 +\pi^0\lambda^3 +\eta^8\lambda^8+\pi^\pm\lambda_{12}^\pm+K^\pm\lambda_{45}^\pm+K^0\lambda_{67}^++ \bar{K}^0\lambda_{67}^-)\nonumber\\
&&+\slashed{\omega}\lambda^0\!+\!\slashed{\rho}^0\lambda^3\!+\!\slashed{\phi}_8\lambda^8\!+\!\slashed{\rho}^\pm\lambda_{12}^\pm\!+\!\slashed{K}^{*\pm}\lambda_{45}^\pm\!+\!\slashed{K}^{*0}\lambda_{67}^+\!+\!\bar{\slashed{K}}^{*0}\lambda_{67}^-\!+\!\slashed{A}^{a}\!\lambda^a i\gamma_5\Bigr]\psi\! -\!\frac{(S^a)^2}{4G_{aa}^-}\! -\!\frac{(\eta^0)^2}{4G_{00}^+}\! -\!\frac{(\pi^0)^2}{4G_{33}^+}-\frac{(\eta^8)^2}{4G_{88}^+}\! -\!\frac{\pi^+\pi^-}{2G_{11}^+}\nonumber\\
&&-\frac{K^+K^-}{2G_{44}^+}-\frac{\bar{K}^0K^0}{2G_{66}^+}+\frac{1}{4G_{\rm V}}\left[(\omega^\mu)^2+(\rho^{0\mu})^2+(\phi_8^\mu)^2+2\rho^{+\mu}\rho^{-}_{\mu}+2K^{*+\mu}K^{*-}_{\mu}+2\bar{K}^{*0\mu}K^{*0}_{\mu}+A^{a\mu}A_{\mu}^{ a}\right]+\cdots
\eea
\end{widetext}
with the matrices $\lambda_{ij}^\pm  \equiv (\lambda_i\pm i\lambda_j)/\sqrt{2}$. In the chiral phases with only chiral condensates $\sigma_i$, we focus on the following part of the Lagrangian:
\bea
\!\!\!\!\!\!\!\mathcal{L}'&=&\bar{\psi}\Bigl[ {\cal G}^{-1}\!-\!i\gamma_5\pi^\pm\lambda_{12}^\pm\!+\!\slashed{\rho}^\pm\lambda_{12}^\pm\Bigr]\psi\!-\!\frac{\pi^+\pi^-}{2G_{11}^+}\!+\!\frac{\rho^{+\mu}\rho^{-}_{\mu}}{2G_{\rm V}}\label{Lagp}
\eea
to study the transition to pion superfluidity or rho superconductivity. Here, ${\cal G}\equiv{\rm diag}(G_{u},G_{d}, G_{s})= [i\slashed{D}-i\gamma^4\left(ig{\cal A}^4+Q_{\rm q}\mu_{\rm Q}+{\mu_{\rm B}\over3}\right)-m]^{-1}$ is the quark propagator in flavor space, with $m={\rm diag}(m_{\rm u},m_{\rm d},m_{\rm s})$ the corresponding dynamical quark mass matrix. Integrating out all quark degrees of freedom, the corresponding action can be bosonized as
\bea
\mathcal{S}'&=&i\ {\rm Tr} \ln\Bigl[ {\cal G}^{-1}-\!i\gamma_5\pi^\pm\lambda_{12}^\pm+\slashed{\rho}^\pm\lambda_{12}^\pm\Bigr]\nonumber\\
&&\ \ \ \ \ \ \ \ \ \ \ \ \ \ \ +\int \di^4 x\left(\frac{\pi^+\pi^-}{2G_{11}^+}-\frac{\rho^{+\mu}\rho^{-}_{\mu}}{2G_{\rm V}}\right),
\eea
where the trace ${\rm Tr}$ is taken over the Dirac, flavor, color, and coordinate spaces.

\begin{widetext}
As discussed in our previous work~\cite{Cao:2026cfl}, the most relevant modes in a magnetic field are $\pi^\pm$ and $\rho^{\pm}_{\pm1}$; Taylor expansion then gives the corresponding quadratic terms as
 \bea
\!\!\mathcal{S}_2&=&\int\! \di^4 x\left(\frac{\pi^+(x)\pi^-(x)}{2G_{11}^+}\!+\!\frac{\rho^{+}_{1}(x)\rho^{-}_{-1}(x)}{2G_{\rm V}}\right)-2 N_c\int\di^4 x \int\di^4 x'\ \pi^+(x')\ {\rm tr}\big[{G}_u(x,x')\,i\gamma_5\,{G}_d(x',x)\,i\gamma_5\big]\ \pi^-(x)\nonumber\\
&&-2N_c\int\di^4 x \int\di^4 x' \ {\rho}^+_{1}(x')\  {\rm tr}\big[{G}_u(x,x')\,\gamma^{+1}_{12}\,{G}_d(x',x)\,\gamma^{-1}_{12}\big]\ {\rho}^-_{-1}(x)
\eea
with $\gamma_{12}^{\pm 1}  \equiv (\gamma^1\pm i\gamma^2)/\sqrt{2}$ and the trace ${\rm tr}$ taken only over the coordinate and Dirac spaces. Choosing the symmetric gauge with $A_\mu=(0,B\,y/2,-B\,x/2,0)$, the $z$-direction angular momentum $l$ and Landau level $n$ are well defined. Then the eigenstates of $\pi^+(x)$ and $\rho^{+}_{1}(x)$ can be written uniformly as $M_{n,l}(q_\parallel,x)\equiv e^{-i\,q_\parallel\cdot x_\parallel}\chi_n^{l}(eB,x_\bot)$, where $q_\parallel\cdot x_\parallel=-q_3x_3-q_4x_4$ with the longitudinal energy-momentum $q_\parallel=(q_3,q_4)$ and $\chi_n^{l}(eB,x_\bot)\equiv \left[{eB\over2\pi}{ n!\over(n+l)!}\right]^{1\over2}{e^{i\, l\theta}}\left({eB{r}^2\over2}\right)^{l\over2}e^{-{eB{r}^2\over4}}L_n^l\left({eB{r}^2\over2}\right)$ are the Landau eigenstates for the transverse dynamics~\cite{Chen:2015hfc,Liu:2017spl,Cao:2019ctl}. The quadratic terms can then be re-expressed in energy-momentum, angular-momentum, and Landau spaces as
 \bea
\!\!\mathcal{S}_2
&=&{1\over V_\bot}\sum_{n=0}^\infty\sum_{l=-n}^\infty\int{\di^2q_\parallel\over(2\pi)^2}\left[\hat{\pi}^+_{n,l}(q_\parallel)D^{-1}_{\pi^\pm}(q_\parallel,n,l)\hat{\pi}^-_{n,l}(q_\parallel)+\hat{\rho}^{+}_{1, (n,l)}(q_\parallel)D^{-1}_{\rho^\pm_{\pm1}}(q_\parallel,n,l)\hat{\rho}^{-}_{-1, (n,l)}(q_\parallel)\right]
\eea
with $V_\bot$ the transverse area and the inverse propagators given by~\cite{Cao:2026cfl}
 \bea
\!\!\!D^{-1}_{\pi^\pm}&=&{1\over2G_{11}^+}-2N_c\!\int\!\di^4 x \!\int\!\di^4 x'\ {e^{-i[q_3(x_3-x_3')+q_4(x_4-x_4')]}}\chi_n^{l*}(eB,x_\bot)\chi_n^{l}(eB,x_\bot'){\rm tr}\big[{G}_u(x,x')\,i\gamma_5\,{G}_d(x',x)\,i\gamma_5\big],\\
\!\!\!D^{-1}_{\rho^\pm_{\pm1}}&=&{1\over2G_V}-2N_c\!\int\!\di^4 x \!\int\!\di^4 x'\ {e^{-i[q_3(x_3-x_3')+q_4(x_4-x_4')]}}\chi_n^{l*}(eB,x_\bot)\chi_n^{l}(eB,x_\bot')\ {\rm tr}\big[{G}_u(x,x')\,\gamma^{+1}_{12}\,{G}_d(x',x)\,\gamma^{-1}_{12}\big].
\eea

Since we proved in our previous work~\cite{Cao:2026cfl} that $D^{-1}_{\pi^\pm}(q_\parallel,n,l)$ and $D^{-1}_{\rho^\pm_{\pm1}}(q_\parallel,n,l)$ are independent of $l$, the quadratic terms can be further reduced to
 \bea
\!\!\mathcal{S}_2
&=&{eB\over2\pi}\sum_{n=0}^\infty\int{\di^2q_\parallel\over(2\pi)^2}\left[\hat{\pi}^+_{n}(q_\parallel)D^{-1}_{\pi^\pm}(q_\parallel,n)\hat{\pi}^-_{n}(q_\parallel)+\hat{\rho}^{+}_{1,n}(q_\parallel)D^{-1}_{\rho^\pm_{\pm1}}(q_\parallel,n)\hat{\rho}^{-}_{-1,n}(q_\parallel)\right]
\eea
with the mesonic fields redefined as $\hat{\pi}^+_{n}\hat{\pi}^-_{n}\equiv {1\over \sum_{l=-n}^\infty 1}\sum_{l=-n}^\infty\hat{\pi}^+_{n,l}\hat{\pi}^-_{n,l}$ and $\hat{\rho}^{+}_{1,n}\hat{\rho}^{-}_{-1,n}\equiv  {1\over \sum_{l=-n}^\infty 1}\sum_{l=-n}^\infty\hat{\rho}^{+}_{1, (n,l)}\hat{\rho}^{-}_{-1, (n,l)}$. Correspondingly, the new inverse propagators are
\bea
\!\!\!D^{-1}_{\pi^\pm}(q_\parallel,n)&=&{1\over2G_{11}^+}-2N_c\int{\di^4\Delta x}\ {e^{-i(q_3\Delta x_3+q_4\Delta x_4)}}P_{n}({\Delta x}_\bot)\ {\rm tr}\big[\tilde{G}_u(\Delta x)\,i\gamma_5\,\tilde{G}_d(-\Delta x)\,i\gamma_5\big],\label{Dpin}\\
\!\!\!D^{-1}_{\rho^\pm_{\pm1}}(q_\parallel,n)&=&{1\over2G_V}-2N_c\int{\di^4\Delta x}\ {e^{-i(q_3\Delta x_3+q_4\Delta x_4)}}P_{n}({\Delta x}_\bot)\  {\rm tr}\big[\tilde{G}_u(\Delta x)\,\gamma^{+1}_{12}\,\tilde{G}_d(-\Delta x)\,\gamma^{-1}_{12}\big],\label{Drhon}
\eea
where $\Delta x\equiv x-x'$ and the transverse projecting function is $P_{n}({\Delta x}_\bot)\equiv e^{-{eB\over4} {\Delta x}_\bot^2} L_n\left({eB\over2}{\Delta x}_\bot^2\right)$. Note that we have removed the gauge-dependent Schwinger phases from the full propagators $G_{f}(x,x')=e^{ i\Phi(q_fB,x_\bot,x'_\bot)}\tilde{G}_f(\Delta x)$ to obtain the effective quark propagators $\tilde{G}_f(\Delta x)$~\cite{Schwinger:1951nm}. In the case of finite isospin chemical potential~\cite{Ke:2026run}, it is more convenient to work in the Landau-level representation~\cite{Chodos:1990vv,Miransky:2015ava}; the explicit quark propagators are then
\bea
	\tilde{G}_f(\Delta x)&=&-{i|q_fB|\over4\pi}\int{\di^2 k_\parallel\over(2\pi)^2}{e^{i[k_3(x_3-x_3')+k_4(x_4-x_4')]}}e^{ -{\left| q_fB \right|\over4} {\bf \Delta x}_\bot^2} \sum_{n=0}^{\infty}{\frac{D_n(q_fB,{\bf \Delta x}_\bot)}{\left( k_{4}^{f} \right) ^2+k_{3}^{2}+m_f^2+2\left| q_fB \right|n}}\nonumber\\
	D_n(q_fB,{\bf \Delta x}_\bot)&=&\left( m_f-k_{4}^{f}\gamma _4-k_3\gamma _3 \right) \left[ \left( 1+i\gamma _1\gamma _2{S}_{q_fB}\right) L_n\left( {\left| q_fB \right|{\bf \Delta x}_\bot^2\over2} \right) -\left( 1-i\gamma _1\gamma _2{S}_{q_fB} \right) L_{n-1}\left( {\left| q_fB \right|{\bf \Delta x}_\bot^2\over2}\right) \right]\nonumber\\
	&&-2i|q_fB|\left( {\Delta x}_1\gamma _1+{\Delta x}_2\gamma _2 \right) L_{n-1}^{1}\left( {\left| q_fB \right|{\bf \Delta x}_\bot^2\over2}\right)\label{Sfx}
\eea
with ${S}_{q_fB}=sgn(q_fB)$ and $k_{4}^{f}\equiv k_4+ i(ig{\cal A}^4+q_{f}\mu_{\rm Q}+{\mu_{\rm B}/3})$.

For our purposes, the lowest energies are most relevant to the exploration of pion superfluidity and rho superconductivity, so we focus on the lowest Landau levels (LLLs) of $\pi^\pm$ and $\rho^{\pm}_{\pm1}$ below. Substituting~\eqref{Sfx} into~\eqref{Dpin} and~\eqref{Drhon} yields the LLL inverse propagators explicitly as~\cite{Cao:2026cfl}
\bea
D^{-1}_{\pi^\pm}(q_\parallel,0)&=&{1\over2G_{11}^+}+2N_c{|q_uB|\over4\pi}{|q_dB|\over4\pi}\int{\di^2k_\parallel\over(2\pi)^2}\sum_{n_u=0}^{\infty}\sum_{n_d=0}^{\infty}{N_{\pi^\pm}(0, n_u, n_d; eB, q_uB, q_dB)\over \left[\left( k_{4}^{u} +q_4\right) ^2+E_{n_u}^2(k_3+q_3)\right]\left[\left( k_{4}^{d} \right) ^2+E_{n_d}^2\right]},\label{Dpi}\\
D^{-1}_{\rho^\pm_{\pm1}}(q_\parallel,0)&=&{1\over2G_V}+2N_c{|q_uB|\over4\pi}{|q_dB|\over4\pi}\int{\di^2k_\parallel\over(2\pi)^2}\sum_{n_u=0}^{\infty}\sum_{n_d=0}^{\infty}{N_{\rho^\pm_{\pm1}}(0, n_u, n_d; eB, q_uB, q_dB)\over \left[\left( k_{4}^{u} +q_4\right) ^2+E_{n_u}^2(k_3+q_3)\right]\left[\left( k_{4}^{d} \right) ^2+E_{n_d}^2\right]},\label{Drho}
\eea
where we use the simpler notation $E_{n_f}(k_3)$ instead of $E_f^{n_f}(k_3)$ without confusion. Here the numerators are, respectively,
\bea
\!\!\!N_{\pi^\pm}&=&
-2\big[(k_4^{u}+q_4)k_4^{d}\!+\!(k_3\!+\!q_3)k_3\!+\!m_um_d\big]
\left[
h(0,n_u\!-\!1, n_d)\!+\!h(0,n_u, n_d\!-\!1)\right]
\!-\!4\left| q_uB \right|\left| q_dB \right|h(1,n_u\!-\!1, n_d\!-\!1)\nonumber\\
&=&-\left\{\big[(k_4^{u}+q_4)k_4^{d}\!+\!(k_3\!+\!q_3)k_3\!+\!m_um_d\big]\left({\left| q_uB \right|\over n_d}+{\left| q_dB \right|\over n_u}\right)
\!+\!\left|2 q_uB \right|\left| 2q_dB\right|\right\} {h(1,n_u\!-\!1, n_d\!-\!1)},
\\
\!\!\!N_{\bar{\rho}_1^{\pm}}&=&-4\big[(k_4^{u}+q_4)k_4^{d}\!+\!(k_3\!+\!q_3)k_3\!+\!m_um_d\big]h(0,n_u, n_d)
\eea
with the auxiliary function
\bea
h(\alpha, n_u, n_d)
&=&{16\pi\over |eB|}\left({2\over|eB|}\right)^{\alpha}{({n_u}\!+\!{n_d}\!+\!\alpha)!\over{n_u}!\,{n_d}!}
{\left({1\over3}\right)^{n_u}\left({2\over3}\right)^{n_d}}.
\eea

\subsubsection{The Ginzburg--Landau Coefficients for the Lowest-Landau-Level Mesons}\label{GLsL}
We study the possibility of pion superfluidity or rho superconductivity within the Ginzburg--Landau approximation~\cite{Ke:2026run,Cao:2026cfl}, assuming these nontrivial superconducting phases to be of type-II. In the lowest Landau level, the decisive Ginzburg--Landau coefficients are related to the inverse meson propagators as ${\cal A}_{\pi^\pm}=D^{-1}_{\pi^\pm}(0,0)$ and ${\cal A}_{\rho^\pm_{\pm1}}=D^{-1}_{\rho^\pm_{\pm1}}(0,0)$~\cite{Ke:2026run,Cao:2026cfl}. At finite temperature $T$, the Euclidean energy $k_4$ in~\eqref{Dpi} and~\eqref{Drho} is replaced by the Matsubara frequency $(2N+1)\pi T$ with $N\in\mathcal{Z}$, and summing over the frequency yields
\bea
\!\!\!{\cal A}_{\pi^\pm}
\!&=&\!{1\over2G_{11}^+}\!-\!2N_c{|q_uB|\over4\pi}{|q_dB|\over4\pi}\!\!\int\!{\di k_3\over 2\pi}\!\sum_{t=\pm}\!\sum_{n_u=0}^{\infty}\!\sum_{n_d=0}^{\infty}\!\!{\big( t\, \mu_{\rm Q}E_{n_u}\!\!\!-\!m_u\Delta m_{\rm q}\big)\!\!\left({\left| n_uq_uB \right|}\!+\!{\left| n_dq_dB \right|}\right)
\!-\!\left|2n_u q_uB \right|\!\left({\left| n_uq_uB \right|}\!-\!{\left| n_dq_dB \right|}\right)\over 4E_{n_u}\left[-\left( tE_{n_u}-\,\mu_{\rm Q}\right) ^2+E_{n_d}^2\right]}\nonumber\\
&&\times\bar{h}(1,n_u, n_d)[1-2F_{u}^{\rm S_{q_u}t}(E_{n_u},L,T,\mu_{\rm Q},\mu_{\rm B})]+(u\leftrightarrow d),\\
{\cal A}_{\rho^\pm_{\pm1}}&=&{1\over2G_V}\!-\!2N_c{|q_uB|\over2\pi}{|q_dB|\over2\pi}\!\int\!{\di k_3\over 2\pi}\!\sum_{t=\pm}\sum_{n_u=0}^{\infty}\sum_{n_d=0}^{\infty}\!{\big(t\, \mu_{\rm Q}E_{n_u}\!\!\!-\!\left|2n_u q_uB \right|\!-\!m_u\Delta m_{\rm q}\big)h(0,n_u, n_d)\over 4E_{n_u}\left[-\left( tE_{n_u}\!-\,\mu_{\rm Q}\right) ^2\!+\!E_{n_d}^2\right]}\nonumber\\
&&\times[1-2F_{u}^{\rm S_{q_u}t}(E_{n_u},L,T,\mu_{\rm Q},\mu_{\rm B})]+(u\!\leftrightarrow \!d)
\eea
with $S_{q_u}$ the sign of $q_u$, $\Delta m_{\rm q}\equiv m_u-m_d$, and $\bar{h}(1,n_u, n_d)\equiv {32\pi\over |eB|^2}{({n_u}+{n_d}-1)!\over{n_u}!\,{n_d}!}
{\left({1\over3}\right)^{n_u-1}\left({2\over3}\right)^{n_d-1}}\theta({n_u}+{n_d}-1)$. Note that in the deconfinement limit $L\rightarrow 1$, if we assume $q_{u}\mu_{\rm Q}+{\mu_{\rm B}/3}\rightarrow\mu_I/2$, the factor $1-2F_{u}^{\rm S_{q_u}t}(E_{n_u},L,T,\mu_{\rm Q},\mu_{\rm B})$ reduces to $\tanh{E_{n_u}+t\,{\mu_{\rm I}\over2}\over 2T}$, obtained in our previous study~\cite{Cao:2026cfl}. Apart from these factors, the other terms are basically the same as those derived in the three-flavor NJL model~\cite{Cao:2026cfl}, provided the correspondence between $\mu_{\rm Q}$ and $\mu_{\rm I}$ is properly understood for charged pions and rho mesons.

The integrals over the thermal distributions $F_{f}^{\rm S_{q_f}t}(E_{n_f},L,T,\mu_{\rm Q},\mu_{\rm B})$ are convergent, whereas the remaining nonthermal terms are divergent and require regularization. It is convenient to separate them as ${\cal A}_{\pi^\pm}={1\over2G_{11}^+}+\Pi^{0}_{\pi^\pm}+\Pi^{T}_{\pi^\pm}$ and ${\cal A}_{\rho^\pm_{\pm1}}={1\over2G_V}+\Pi^{0}_{\rho^\pm_{\pm1}}+\Pi^{T}_{\rho^\pm_{\pm1}}$, where
\bea
\Pi^{0}_{\pi^\pm}
&=&-2N_c{|q_uB|\over4\pi}{|q_dB|\over4\pi}\int{\di k_3\over 2\pi}\sum_{n_u=0}^{\infty}\sum_{n_d=0}^{\infty}{\bar{h}(1,n_u, n_d)}{E_{n_u}+E_{n_d}\over 4E_{n_u}E_{n_d}}\left[ {\left({\left| n_uq_uB \right|}\!+\!{\left| n_dq_dB \right|}\right)g(n_u, n_d)
}+{8{\left| n_uq_uB \right|}{\left| n_dq_dB \right|}
\over\left(E_{n_u}+E_{n_d}\right)^2}\right]\nonumber\\
&&\left[1+{\mu_{\rm Q}^2\over \left(E_{n_u}+E_{n_d}\right)^2-\mu_{\rm Q}^2}\right] ,\label{Pi0pi}\\
\Pi^{T}_{\pi^\pm}&=&2N_c{|q_uB|\over4\pi}{|q_dB|\over4\pi}\int{\di k_3\over 2\pi}\sum_{t=\pm}\sum_{n_u=0}^{\infty}\sum_{n_d=0}^{\infty}{\big( t\, \mu_{\rm Q}E_{n_u}\!-\!m_u\Delta m_{\rm q}\big)\left({\left| n_uq_uB \right|}\!+\!{\left| n_dq_dB \right|}\right)
\!-\!\left|2n_u q_uB \right|\left({\left| n_uq_uB \right|}\!-\!{\left| n_dq_dB \right|}\right)\over 2E_{n_u}\left[-\left( tE_{n_u}-\,\mu_{\rm Q}\right) ^2+E_{n_d}^2\right]}\nonumber\\
&&\times{\bar{h}(1,n_u, n_d)}F_{u}^{\rm S_{q_u}t}(E_{n_u},L,T,\mu_{\rm Q},\mu_{\rm B})+(u\leftrightarrow d);\label{PiTpi}\\
\nonumber\\
\nonumber\\
\Pi^{0}_{\rho^\pm_{\pm1}}
&=&-2N_c{|q_uB|\over2\pi}{|q_dB|\over2\pi}\int{\di k_3\over 2\pi}\sum_{n_u=0}^{\infty}\sum_{n_d=0}^{\infty}h(0,n_u, n_d)g(n_u, n_d){E_{n_u}+E_{n_d}\over 4E_{n_u}E_{n_d}}\left[1+{\mu_{\rm Q}^2\over \left(E_{n_u}+E_{n_d}\right)^2-\mu_{\rm Q}^2}\right],\label{Pi0rho}\\
\Pi^{T}_{\rho^\pm_{\pm1}}&=&2N_c{|q_uB|\over2\pi}{|q_dB|\over2\pi}\!\int\!\!{\di k_3\over 2\pi}\!\sum_{t=\pm}\!\sum_{n_u=0}^{\infty}\!\sum_{n_d=0}^{\infty}\!\!{\big(t\, \mu_{\rm Q}E_{n_u}\!\!\!-\!\left|2n_u q_uB \right|\!-\!m_u\Delta m_{\rm q}\big)\over 2E_{n_u}\left[\!-\!\left( tE_{n_u}\!\!-\!\mu_{\rm Q}\right) ^2\!+\!E_{n_d}^2\right]}{h(0,n_u, n_d)}F_{u}^{\rm S_{q_u}t}(E_{n_u},L,T,\mu_{\rm Q},\mu_{\rm B})\!+\!(u\!\leftrightarrow\! d)\nonumber\\\label{PiTrho}
\eea
with $g(n_u, n_d)\equiv{1}-{\left(\Delta m_{\rm q}^2
+\left({2\left| n_uq_uB \right|}\!+\!{2\left| n_dq_dB \right|}\right)\right)
\over\left(E_{n_u}+E_{n_d}\right)^2}$. Although we start with finite $\mu_{\rm B}$ and $\mu_{\rm Q}$, only $\mu_{\rm Q}$ dependence appears in the divergent parts~\eqref{Pi0pi} and~\eqref{Pi0rho}, consistent with our earlier observation in the three-flavor NJL model. This means that the baryon chemical potential enters only through $F_{f}^{\rm S_{q_f}t}(E_{n_f},L,T,\mu_{\rm Q},\mu_{\rm B})$ in the convergent thermal parts~\eqref{PiTpi} and~\eqref{PiTrho} of these Ginzburg--Landau coefficients.

Similar to the case in isospin matter~\cite{Cao:2026cfl}, the divergent parts $\Pi^{0}$ can be regularized as $\Pi^{0r}=\Pi^{\Lambda}+\Pi^{\rm B}+\Pi^{\rm B,\mu_{\rm Q}}$, with the explicit expressions
\bea
\Pi^{\Lambda}_{\pi^\pm}&=&-N_c\int_0^\Lambda\!\! {2k^2dk\over\pi^2}\frac{(E_{\rm u}E_{\rm d}\!+\!{m_{\rm u}}{m_{\rm d}}\!+\!k^2)(E_{\rm u}\!+\!E_{\rm d})}{E_{\rm u}E_{\rm d}[(E_{\rm u}\!+\!E_{\rm d})^2\!-\!\mu_{\rm Q}^2]},\\
\Pi^{\rm B}_{\pi^\pm}&=&-{N_c\over4\pi^2}\!\!\int_0^\infty\!\!\!{\di s\over s}\!\!\int_{-1}^1\!\! {\di u}\Bigg\{{e^{-s\left(m_u^2u^+\!+m_d^2u^-\right)}\over 1+eBs\,R(B, s, u)}\!\!\Bigg[\!\!\left(m_um_d\!+\!{1\over s}\right)\!\!{1\!-\!\tanh{B_{\rm u}^s}^+\tanh{B_{\rm d}^s}^-\over {\tanh{B_{\rm u}^s}^+\over B_{\rm u}^s}+{\tanh{B_{\rm d}^s}^-\over B_{\rm d}^{s}}}+{(1\!-\!\tanh^2\!{B_{\rm u}^s}^+)(1\!-\!\tanh^2\!{B_{\rm d}^s}^-)\over s\left({\tanh{B_{\rm u}^s}^+\over B_{\rm u}^s}+{\tanh{B_{\rm d}^s}^-\over B_{\rm d}^{s}}\right)^2}\nonumber\\
&&{1\over 1+eBs\,R(B, s, u)}\Bigg]-{e^{-s\left(m_u^2u^+\!+m_d^2u^-\right)}\over 1+eBs{1-u^2\over4}}\left[m_um_d\!+\!{1\over s}\left(1+{1\over 1+eBs{1-u^2\over4}}\right)\right]\Bigg\},\\
\Pi^{\rm B,\mu_{\rm Q}}_{\pi^\pm}\!&=&\!-2N_c{\mu_Q^2}\!\!\int_{-\infty}^\infty\!\!\!{\di k_3\over 2\pi}\!\!\left[{|q_uB|\over4\pi}{|q_dB|\over4\pi}\!\!\sum_{n_u=0}^{N}\!\sum_{n_d=0}^{2N}\!\!\bar{h}(1,n_u, n_d){ \left(E_{n_u}\!\!\!+\!E_{n_d}\right)^2\!{\left({\left| n_uq_uB \right|}\!+\!{\left| n_dq_dB \right|}\right)g(n_u, n_d)
}\!\!+\!{8{\left| n_uq_uB \right|}{\left| n_dq_dB \right|}}\over 4E_{n_u}E_{n_d}\left(E_{n_u}+E_{n_d}\right)\left(\left(E_{n_u}+E_{n_d}\right)^2-\mu_{\rm Q}^2\right)}\right.\nonumber\\
&&\!\!\!\!\!\!\!\!\!\!\!\!\!\!\!\!\!\left.-{|q_uB'|\over4\pi}\!{|q_dB'|\over4\pi}\!\!\sum_{n_u=0}^{N'}\!\sum_{n_d=0}^{2N'}\!\!{\left(E_{n_u}'\!\!\!+\!E_{n_d}'\right)^2\!\!g'(n_u, n_d)\!\left(
h'(0,n_u\!\!-\!1, n_d)\!+\!h'(0,n_u, n_d\!-\!1)\right)\!+\!{4h'(1,n_u\!\!-\!1, n_d\!-\!1)q_uB'q_dB'}\over 2E_{n_u}'E_{n_d}'\left(E_{n_u}'\!+\!E_{n_d}'\right)\left(\left(E_{n_u}'+E_{n_d}'\right)^2-\mu_{\rm Q} ^2\right)}\right]\!;
\\
\nonumber\\
\Pi^{\Lambda}_{\rho^\pm_{\pm1}}\!&=&\!-\!N_c\!\int_0^\Lambda\!\! {2k^2dk\over\pi^2}\frac{(E_{\rm u}E_{\rm d}\!+\!{m_{\rm u}}{m_{\rm d}}\!+\!{k^2\over3})(E_{\rm u}\!+\!E_{\rm d})}{E_{\rm u}E_{\rm d}[(E_{\rm u}\!+\!E_{\rm d})^2\!-\!\mu_{\rm Q}^2]}\!-\!{N_c}\!\int_0^\Lambda\!\! {k^2dk\over\pi^2}\left\{{{q_{\rm u}B}\over(E_{\rm u}\!+\!E_{\rm d})^2}\left[\left(\frac{E_{\rm u}E_{\rm d}\!+\!{m_{\rm u}}{m_{\rm d}}\!+\!{k^2\over3}}{E_{\rm u}^3}\!+\!{1\over E_{\rm u}}\!+\!{1\over E_{\rm d}}\right)\right.\right.\nonumber\\
&&\left.\left.-\frac{[(m_{\rm u}\!-\!m_{\rm d})^2\!+\!{4\over3}k^2]}{E_{\rm u}^2E_{\rm d}}\right]\!-\!(u\leftrightarrow d)\right\},\\
\Pi^{\rm B}_{\rho^\pm_{\pm1}}\!&=&\!-{N_c\over4\pi^2}\!\!\int_0^\infty\!\!\!{\di s\over s}\!\!\int_{-1}^1\!\!\!\! {\di u}~{e^{-s\left(m_u^2u^+\!+m_d^2u^-\right)}}\!\!\left(\!m_um_d\!+\!{1\over s}\right)\!\!\!\left[{\left(1\!+\!\tanh{B_{\rm u}^s}^+\right)\!\left(1\!-\!\tanh{B_{\rm d}^s}^-\right)\over [1\!+\!eBs\,R(B, s, u)]\!\left({\tanh\!{B_{\rm u}^s}^+\over B_{\rm u}^s}\!+\!{\tanh\!{B_{\rm d}^s}^-\over B_{\rm d}^{s}}\right)}\!-\!{1\!+\!{B_{\rm u}^s}^+\!\!\!-\!\!{B_{\rm d}^s}^-\over 1\!+\!{1-u^2\over 4}eBs}\right]\!,\\
\Pi^{\rm B,\mu_{\rm Q}}_{\rho^\pm_{\pm1}}\!&=&-2N_c\mu_{\rm Q}^2\int_{-\infty}^\infty\!\!\!{\di k_3\over 2\pi}\!\Bigg[{|q_uB|\over2\pi}{|q_dB|\over2\pi}\!\!\sum_{n_u=0}^{N}\!\sum_{n_d=0}^{2N}\!{{h(0,n_u, n_d)}g(n_u, n_d)\left(E_{n_u}\!+\!E_{n_d}\right)\over 4\,E_{n_u}E_{n_d}\left(\left(E_{n_u}+E_{n_d}\right)^2-\mu_{\rm Q} ^2\right)}-\!{|q_uB'|\over2\pi}{|q_dB'|\over2\pi}\sum_{n_u=0}^{N'}\sum_{n_d=0}^{2N'}\nonumber\\
&&{{h'(0,n_u, n_d)}\over 4\,E_{n_u}'E_{n_d}'}{g'(n_u, n_d)(E_{n_u}'\!+\!E_{n_d}')\over \left(E_{n_u}'+E_{n_d}'\right)^2-\mu_{\rm Q} ^2}\!\Bigg].
\eea
Here, $u^\pm={1\pm u\over2}$, $B_{f}^{s}\equiv q_fBs$, ${B_{\rm u}^s}^+\equiv q_uBs{1+u\over2}$, ${B_{\rm d}^s}^-\equiv q_dBs{1-u\over2}$, and the auxiliary functions are defined as $g'(n_u, n_d)\equiv g(n_u, n_d)|_{B\rightarrow B'}$, $R(B, s, u)\equiv{{\tanh{B_{\rm u}^s}^+\over B_{\rm u}^s}{\tanh{B_{\rm d}^s}^-\over B_{\rm d}^{s}}}/\left({{\tanh{B_{\rm u}^s}^+\over B_{\rm u}^s}+{\tanh{B_{\rm d}^s}^-\over B_{\rm d}^{s}}}\right)$, and
\bea
\!\!\!\!\!\!\!h'(\alpha, n_u, n_d)\!=\!{16\pi\over |eB|}\left({2\over|eB|}\right)^{\alpha}\!\frac{(n_u\!+\!n_d\!+\!\alpha)!}{n_u!\,n_d!}
\frac{(b'\!-\!\tilde{q}_u')^{n_u}(b'\!-\!\tilde{q}_d')^{n_d}}{{b'}^{n_u+n_d+\alpha+1}}\,
{}_2F_1\!\left(
-n_u,-n_d;\,-n_u-n_d-\alpha;\,
\frac{b'(b'\!-\!\tilde{q}_u'\!-\!\tilde{q}_d')}{(b'\!-\!\tilde{q}_u')(b'\!-\!\tilde{q}_d')}
\right)
\eea
with $b'\equiv{1+\tilde{q}_u'+\tilde{q}_d'\over2}$, $\tilde{q}_u'\equiv q_u B'/(eB)$, and $\tilde{q}_d'\equiv q_d B'/(eB)$. Note that $B'$ is set to be small to mimic the vanishing magnetic field limit, $E_{n_f}'=E_{n_f}|_{B\rightarrow B'}$, and the corresponding cutoff to Landau levels are given by $N'=BN/B'$~\cite{Ke:2026run}.

In total, the regularized Ginzburg--Landau coefficients are ${\cal A}_{\pi^\pm}={1\over2G_{11}^+}+\Pi^{\Lambda}_{\pi^\pm}+\Pi^{\rm B}_{\pi^\pm}+\Pi^{\rm B,\mu_{\rm Q}}_{\pi^\pm}+\Pi^{T}_{\pi^\pm}$ for ${\pi^\pm}$ and ${\cal A}_{\rho^\pm_{\pm1}}={1\over2G_V}+\Pi^{\Lambda}_{\rho^\pm_{\pm1}}+\Pi^{\rm B}_{\rho^\pm_{\pm1}}+\Pi^{\rm B,\mu_{\rm Q}}_{\rho^\pm_{\pm1}}+\Pi^{T}_{\rho^\pm_{\pm1}}$ for ${\rho^\pm_{\pm1}}$, respectively. According to Ginzburg--Landau theory~\cite{Cao:2021rwx}, a negative ${\cal A}$ usually indicates an instability toward boson condensation; therefore, the thresholds for pion superfluidity and rho superconductivity are determined by requiring ${\cal A}_{\pi^\pm}=0$ and ${\cal A}_{\rho^\pm_{\pm1}}=0$, respectively.

\end{widetext}

\section{Numerical Results}\label{numerical}
\begin{figure*}[!tb]
	\begin{center}
	\includegraphics[width=0.8\textwidth]{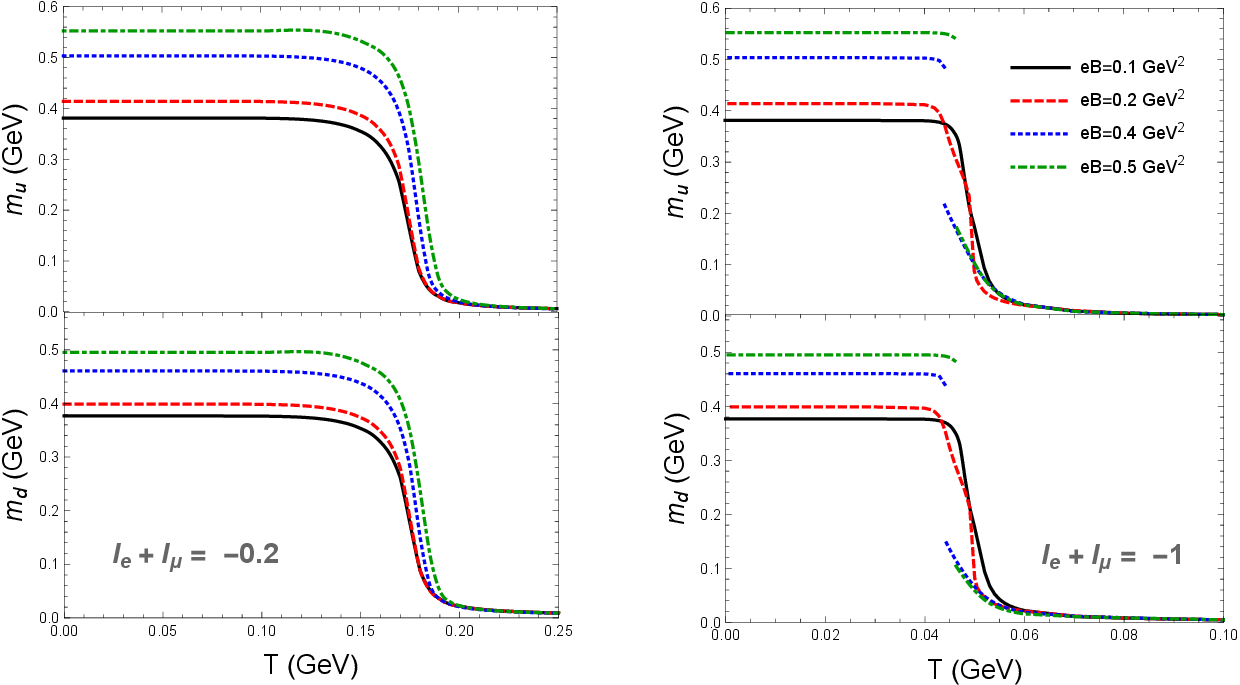}
		\caption{The light quark masses $m_{\rm u}$ (upper) and $m_{\rm d}$ (lower) as functions of the temperature $T$ for several values of the magnetic field in the cases $l_{\rm e}+l_{\rm \mu}=-0.2$ (left) and $-1$ (right).}\label{ml}
	\end{center}
\end{figure*}

In this section, we perform numerical calculations to explore the QCD epoch of the early Universe with the constraints $n^{\rm Q}=0$, $b=8.6\times10^{-11}$~\cite{Planck:2015fie}, and $l=-0.012$~\cite{Oldengott:2017tzj}. Since each lepton flavor is not well constrained, we vary the light-flavor part, $l_{\rm e}+l_{\rm \mu}$, to study the effect of lepton-flavor asymmetry. Within the light-flavor part, the relative ratio between $l_{\rm e}$ and $l_{\rm \mu}$ does not affect the results significantly~\cite{Cao:2021gfk}; thus, following the previous convention~\cite{Cao:2022fow}, we set $l_{\rm e}=0$. Another important ingredient in this work is the primordial magnetic field, which has been estimated to lie in the range $eB=10^{-2}$--$1\,({\rm GeV}^2)$~\cite{Cao:2022fow}. We check the possibility of pion superfluidity or rho superconductivity by choosing different values of $l_{\rm e}+l_{\rm \mu}$ and $eB$, and sketch their regimes in the $T-(l_{\rm e}+l_{\rm \mu})$ plane for several values of $eB$.

For the full numerical computations, the heavy $\tau$ lepton is neglected in the electroweak sector, and the electron and muon masses are taken from the Particle Data Group as $m_{\rm e}=0.53\,{\rm MeV}$ and $m_\mu=113\,{\rm MeV}$. For the strong-interaction sector, the model parameters of the extended PNJL model are fixed as~\cite{Zhuang:1994dw,Rehberg:1995kh}
\bea
&& m_{\rm 0u}\!=\!m_{\rm 0d}\!=\!5.5\,{\rm MeV},\, m_{\rm 0s}\!=\!140.7\,{\rm MeV},\, \Lambda\!=\!602.3\,{\rm MeV},\nonumber\\ 
&&G\Lambda^2\!=\!1.835,\, K\Lambda^5\!=\!12.36,\, G_V\Lambda^2=1.522.
\eea

First, we explore the features of the trivial chiral phases by evolving the temperature $T$ continuously as the early Universe cools, for several values of the light-lepton number $l_{\rm e}+l_{\rm \mu}$ and the primordial magnetic field $eB$. For $l_{\rm e}+l_{\rm \mu}=-0.2$ and $-1$, the light quark masses are shown in Fig.~\ref{ml}. For $l_{\rm e}+l_{\rm \mu}=-0.2$, the chiral phase transitions are crossover regardless of the magnetic field, and the pseudocritical temperature increases with the magnetic field because the inverse magnetic catalysis is not well accounted for in this work. For $l_{\rm e}+l_{\rm \mu}=-1$, the chiral phase transitions are crossover for smaller magnetic fields but first order for larger ones, and the (pseudo)critical temperature varies nonmonotonically with the magnetic field. This nonmonotonic behavior can be understood as a de Haas--van Alphen effect arising from the interplay between large chemical potentials and the magnetic field~\cite{Cao:2021rwx}. The discovery of a first-order chiral phase transition is both interesting and important, since gravitational waves can be produced directly during the transition and may then be detected as relics in the present-day Universe~\cite{Witten:1984rs}.

\begin{figure*}[!tb]
	\begin{center}
	\includegraphics[width=0.8\textwidth]{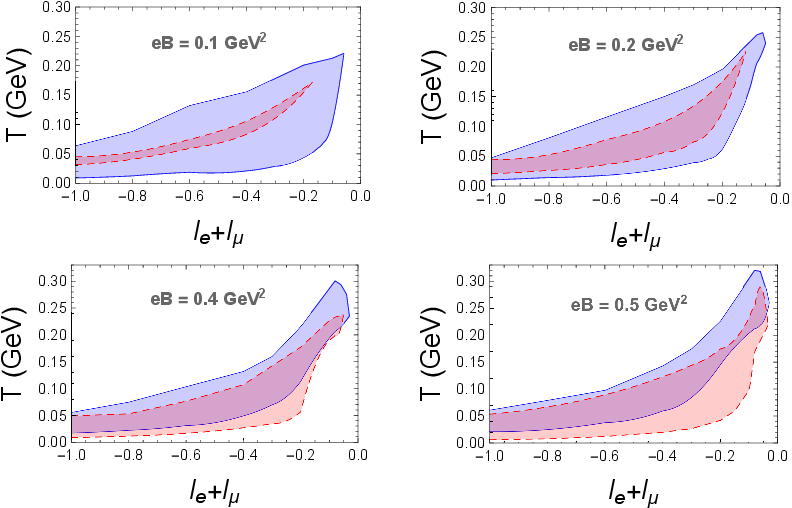}
		\caption{The regimes of pion superfluidity (blue areas with solid boundaries) and rho superconductivity (red areas with dashed boundaries) in the $T-(l_{\rm e}+l_{\rm \mu})$ plane for several values of the magnetic field.}\label{pd}
	\end{center}
\end{figure*}

However, once the possibility of pion superfluidity and rho superconductivity is taken into account, the existence of a first-order phase transition becomes ambiguous. As mentioned above, the regimes of pion superfluidity and rho superconductivity are determined by calculating the phase boundaries between them and the chiral phases~\cite{Cao:2021rwx}. Applying the threshold conditions ${\cal A}_{\pi^\pm}=0$ and ${\cal A}_{\rho^\pm_{\pm1}}=0$, we show the regimes together in Fig.~\ref{pd} for different magnetic fields, with their far-right boundaries constrained by extrapolations. Indeed, these nontrivial phases can exist over wide ranges of the physical parameters, although the pion-superfluidity regime shrinks with increasing magnetic field while the rho-superconductivity regime expands, owing to the different responses of their lowest energies to the magnetic field~\cite{Ke:2026run,Cao:2026cfl}. Compared with Fig.~\ref{ml}, the critical regions of the chiral phase transitions are well covered by these regimes, regardless of the value of $l_{\rm e}+l_{\rm \mu}$. Thus, the first-order phase transitions found in Fig.~\ref{ml} could be washed out by the new phases, similar to the case of increasing isospin chemical potential~\cite{Cao:2016ats}.

Focusing on the nontrivial superconducting phases themselves, we find several important properties:

1. The pion-superfluidity regime is much larger when it is assumed to be a type-II rather than a type-I superconductor, consistently confirming the conclusion from chiral perturbation theory that pion superfluidity is type-II~\cite{Cao:2022fow}. For the smallest magnetic field, $eB=0.1\ {\rm GeV}^2$, the regime is consistent with that for vanishing $eB$ in our earlier work~\cite{Cao:2021gfk}, where the upper temperature limit was found to be $T\sim0.21~{\rm GeV}$. This is expected because the phase boundary should vary more smoothly with the magnetic field for a continuous phase transition.

2. For smaller magnetic fields, the rho-superconductivity regimes are completely covered by the pion-superfluidity regimes, indicating that the former is disfavored within the latter, following the discussion in the absence of a magnetic field~\cite{Brauner:2016lkh}. However, for larger magnetic fields, the lower parts of the rho-superconductivity regimes extend well beyond the pion-superfluidity regimes. Thus, rho superconductivity is more favored than pion superfluidity at low temperature and large magnetic field, consistent with the findings in the NJL model~\cite{Ke:2026run,Cao:2026cfl}. Nevertheless, the upper parts of the rho-superconductivity regimes are still covered by the pion-superfluidity regimes, so there could be mixed phases or abrupt phase transitions in the overlapping regions. We expect the phase transitions to evolve smoothly across the mixed phases, but abrupt transitions between distinct phases are probably first order.

3. For pion superfluidity, the temperature width tends to decrease with increasing $|l_{\rm e}+l_{\rm \mu}|$, regardless of the magnetic field. Usually, a larger $|l_{\rm e}+l_{\rm \mu}|$ implies larger chemical potentials, which catalyze chiral-symmetry restoration and consequently enhance the effective pion mass at lower temperatures. Thus, the decrease in the temperature width with larger $|l_{\rm e}+l_{\rm \mu}|$ occurs because the enhancement of the effective pion mass overwhelms that of $\mu_{\rm Q}$. For rho superconductivity, by contrast, the temperature width appears to remain approximately constant as $|l_{\rm e}+l_{\rm \mu}|$ increases, regardless of the magnetic field. We therefore expect that rho superconductivity could completely overwhelm pion superfluidity when the magnetic field or $|l_{\rm e}+l_{\rm \mu}|$ is sufficiently large.

\section{Summary and Perspectives}\label{summary}
In this work, we explore the nontrivial QCD phases of the early Universe in the presence of lepton-flavor asymmetry and a primordial magnetic field by adopting the PNJL model for the strong-interaction sector. According to previous studies~\cite{Adhikari:2015wva,Adhikari:2018fwm}, the nontrivial pion superfluid and rho superconductor are type-II superconductors; that is, the phase transitions from the trivial chiral phases to these phases are of second order in an external magnetic field. Therefore, the results of our previous work~\cite{Cao:2022fow}, which assumed the pion superfluid to be a type-I superconductor, are not valid and require the calculations to be redone. Another important motivation is that rho superconductivity was found to be more favored than pion superfluidity in a strong magnetic field~\cite{Ke:2026run,Cao:2026cfl}; hence we must check the possibility of rho superconductivity in the early Universe. The strategy is to sketch the phase boundaries between the trivial chiral phases and the nontrivial superconducting phases, which constrain the regimes of the latter, within the Ginzburg--Landau approximation.

The trivial chiral phases provide the basis for searching for the nontrivial superconducting phases. Numerical calculations show that the chiral phase transitions are crossover regardless of the magnetic field when the light-flavor lepton number $l_{\rm e}+l_{\rm \mu}$ is small, whereas they are crossover for smaller magnetic fields but first order for larger ones when $l_{\rm e}+l_{\rm \mu}$ is large. The phase boundaries are then determined by requiring the Ginzburg--Landau coefficients to vanish. Because the critical regions of the chiral phase transitions are well covered by the pion-superfluidity and rho-superconductivity regimes, it becomes ambiguous whether the first-order phase transitions still exist. Focusing on the nontrivial phases themselves, we summarize several important findings: 1. The pion-superfluidity regime is much larger when it is assumed to be a type-II rather than a type-I superconductor, consistently confirming its type-II nature. 2. The rho-superconductivity regime extends well beyond the pion-superfluidity regime for a large magnetic field, indicating that rho superconductivity could be the true ground state in the early Universe. 3. Rho superconductivity could completely overwhelm pion superfluidity when the magnetic field or $|l_{\rm e}+l_{\rm \mu}|$ is large enough.

This work establishes the important expectation that both pion superfluidity and rho superconductivity can exist in the QCD epoch of the early Universe as the lepton-flavor asymmetry and primordial magnetic field vary. At large magnetic fields, a partially overlapping regime between pion superfluidity and rho superconductivity exists, and whether a first-order transition can occur within this regime remains unknown. Since a first-order transition is a prerequisite for producing the characteristic gravitational waves of the QCD epoch~\cite{Witten:1984rs}, which then propagate to the present-day Universe, it is crucial to clarify the nature of the phase evolution in this overlapping regime in future work. Nevertheless, even if the overlapping regime is found to be a mixed phase, the presence of pinned vortices of charged-pion and rho condensates could strongly break the axial symmetry of the early Universe and give rise to more continuous gravitational-wave emission, analogous to the study of neutron stars~\cite{Haskell:2022pqt}.

\section*{Acknowledgment}
G.C. is funded by the National Natural Science Foundation of China with Grant Nos. 12447102 and 12575152, and the Natural Science Foundation of Guangdong Province with Grant No. 2024A1515011225.

\end{document}